\pdfoutput=1
\documentclass[journal]{IEEEtran}
\usepackage{amsmath, amssymb, amsthm}
\usepackage{graphicx}
\usepackage{booktabs}
\usepackage{cite}
\usepackage[hidelinks]{hyperref}

\newtheorem{lemma}{Lemma}
\newtheorem{theorem}{Theorem}
\newtheorem{corollary}{Corollary}
\newtheorem{proposition}{Proposition}
\theoremstyle{definition}
\newtheorem{example}{Example}
\newtheorem{remark}{Remark}

\newcommand{\one}{\mathbf{1}}
\newcommand{\tr}{^\top}
\newcommand{\OO}{\mathcal{O}}
\newcommand{\norm}[1]{\lVert #1\rVert}
\newcommand{\ip}[2]{\langle #1, #2\rangle}
\newcommand{\kmax}{\bar{\kappa}}
\newcommand{\topo}[1]{\textsf{#1}}

\begin{document}

\title{When Does Opponent Inference Hurt? Topology-Dependent Centroid Bias in Competing Diffusion Networks}

\author{Ye~Wei and Chengcheng~Wang%
\thanks{Y. Wei is with Zhejiang Galaxis Technology Group Co., Ltd., Jiaxing, China. C. Wang is with Aicadium, Singapore. Code will be released at \href{https://github.com/weiye9123/competing-networks-centroid-bias}{\nolinkurl{github.com/weiye9123/competing-networks-centroid-bias}}. Text was drafted and edited with Claude (Anthropic) and the simulation code written with Codex (OpenAI); the authors verified all derivations, results, and references.}}

\markboth{Wei and Wang: Topology-Dependent Centroid Bias in Competing Diffusion Networks}{Wei and Wang: Topology-Dependent Centroid Bias in Competing Diffusion Networks}

\maketitle

\begin{abstract}
Diffusion strategies for two-team competing networks may add an inference step, scaled by $\kappa$, that predicts the opponent's update. A recent analysis concluded that this step accelerates convergence but can degrade steady-state accuracy through persistent gradient noise. For quadratic zero-sum games, we show the degradation is a deterministic centroid bias caused by heterogeneous objectives: on the published benchmark, standard inference raises the centroid mean-square error $15.3$-fold while its noise-induced component falls by $6.4\%$. Two coupled cross-team offsets set the bias exactly. Inference attenuates the sampling error of observing a team through unrepresentative agents and adds an offset at unrepresentative receiving agents; we give necessary and sufficient topology conditions for each term to vanish. The benchmark has no sampling error, so inference can only increase its bias. On $200$ random sparse networks at the same step size, standard inference lowers the squared centroid bias in $177$ cases, by a median factor of $12$, leaving own-strategy disagreement unchanged to leading order. An attenuation model predicts the sign of the change in over $99\%$ of $1400$ networks.
\end{abstract}


\section{Introduction}

\IEEEPARstart{M}{ulti-agent} learning over competing networks arises when agents cooperate within teams while competing against adversaries, as in two-network zero-sum, $N$-coalition, and multicluster games \cite{lou2016,ye2018,meng2023,deng2024} under partial-decision information \cite{pavel2020,ye2023}. Under constant step sizes and noisy gradients, decentralized diffusion strategies \cite{chen2012,yu2017}---including competing diffusion (CD) \cite{vlaski2021,shashkov2025} and adapt-then-combine with inference-then-combine (ATC-ITC) \cite{zhao2026tsp,perng2026}---track the Nash equilibrium without central coordination.

ATC-CITC \cite{zhao2026mlsp} bridges the two by scaling each agent's local inference step by $\kappa \ge 0$ ($\kappa = 0$: CD; $\kappa = 1$: ATC-ITC). Its mean-square bound has a contraction penalty proportional to $(1-\kappa)^2$ and a steady-state term growing as $\kappa^2\mu(\sigma^2 + G^2)$, where $\sigma^2$ bounds the gradient-noise variance and $G$ the gradient disagreement across agents. In \cite{zhao2026mlsp} this term is read as persistent gradient noise that can degrade steady-state performance; $\kappa > 1$ is reported to be worse than ATC-ITC in both speed and accuracy, and a stage-wise switch from $\kappa = 1$ to $0$ is proposed.

A worst-case bound adds the noise and heterogeneity contributions and cannot capture signs, so which of them drives the degradation, and on which topologies, has remained open. The bias at stake is the competing-network counterpart of the $\OO(\mu)$ heterogeneity bias of diffusion, which exact diffusion \cite{yuan2019} and gradient tracking \cite{qu2018} remove in single-network optimization; we analyze the recursion of \cite{zhao2026mlsp} as given. For the quadratic zero-sum game simulated in \cite{zhao2026mlsp}, the local second-order model of diffusion mean-square-deviation analysis \cite{sayed2014,chen2015}, we characterize the steady-state centroid bias exactly. The results agree with the bound of \cite{zhao2026mlsp} but change its interpretation:
\begin{itemize}
    \item \emph{Bias, not noise:} on the benchmark, the $\kappa$-dependent degradation is a deterministic centroid bias driven by target heterogeneity; the noise-induced centroid variance falls by $6.4\%$ at $\kappa = 1$. Two cross-team offsets obeying an exact $2\times 2$ system set the bias, and own-strategy disagreement within teams is $\kappa$-independent at leading order (Lemma~\ref{lem:own}, Theorem~\ref{thm:main}, Corollary~\ref{cor:affine}).
    \item \emph{Two effects, two conditions:} inference attenuates the sampling error with which each team is observed and adds an offset of its own; Theorem~\ref{thm:zero} gives necessary and sufficient topology conditions for each term to vanish.
    \item \emph{No intrinsic trade-off:} a network with two agents per team cancels the bias exactly at $\kappa = 1/2$ (Example~\ref{ex:twonode}); on random sparse networks at the benchmark step size, $\kappa = 1$ lowers the centroid bias in $177$ of $200$ cases (median $12\times$), and the attenuation model of Corollary~\ref{cor:affine} predicts the sign of the change.
\end{itemize}

\section{Problem Setup}

Two teams $\mathcal{N}^{(1)}, \mathcal{N}^{(2)}$ have $K_1, K_2$ agents; we follow \cite{zhao2026mlsp} with $M$ the per-team strategy dimension ($x, y \in \mathbb{R}^M$). Intra-team combination matrices $A_t$ are left-stochastic and primitive with Perron vectors $p_t > 0$ ($A_t p_t = p_t$, $\one\tr p_t = 1$). The cross-team matrix $C$ is left-stochastic and irreducible; write $C\tr = \bigl(\begin{smallmatrix} D_1 & H_1 \\ H_2 & D_2 \end{smallmatrix}\bigr)$ with $D_t = C^{(t)\top}$, $H_1 = C^{(21)\top}$, and $H_2 = C^{(12)\top}$, so $D_t\one + H_t\one = \one$. Irreducibility gives $\lambda_t \triangleq \rho(D_t) < 1$; let $\varepsilon_t \triangleq 1 - \lambda_t$ and $\eta_t \triangleq 2\mu/\varepsilon_t$.

We study the quadratic game of \cite[eq.~(38)]{zhao2026mlsp}, $J_k^{(1)} = x\tr y + \norm{x - \mathbf{a}_k^{(1)}}^2 - \norm{y - \mathbf{b}_k^{(1)}}^2$ and $J_{k'}^{(2)} = -x\tr y - \norm{x - \mathbf{a}_{k'}^{(2)}}^2 + \norm{y - \mathbf{b}_{k'}^{(2)}}^2$. Coordinates decouple for general targets $\mathbf{a}_k^{(t)}, \mathbf{b}_k^{(t)} \in \mathbb{R}^M$, so we analyze one coordinate and sum over coordinates. For one coordinate, let $a^{(t)}, b^{(t)} \in \mathbb{R}^{K_t}$ satisfy $p_1\tr a^{(1)} = p_2\tr a^{(2)} = \bar{a}$ and $p_1\tr b^{(1)} = p_2\tr b^{(2)} = \bar{b}$, and set $\tilde{a}^{(t)} = a^{(t)} - \bar{a}\one$, $\tilde{b}^{(t)} = b^{(t)} - \bar{b}\one$. The Nash equilibrium satisfies
\begin{equation}
2x^\star + y^\star = 2\bar{a}, \qquad -x^\star + 2y^\star = 2\bar{b}. \label{eq:ne}
\end{equation}
With step size $\mu$, $\kappa \ge 0$, and $r \triangleq \kappa\mu$, the noise-free ATC-CITC recursion \cite[Alg.~1]{zhao2026mlsp} for own strategies $(X_1, Y_2)$ and opponent estimates $(Y_1, X_2)$ is
\begin{equation}
\begin{aligned}
X_1^+ &= A_1\tr\big[(1-2\mu)X_1 - \mu Y_1 + 2\mu a^{(1)}\big], \\
Y_2^+ &= A_2\tr\big[(1-2\mu)Y_2 + \mu X_2 + 2\mu b^{(2)}\big], \\
Y_1^+ &= H_1 Y_2^+ + D_1\big[(1-2r)Y_1 + r(X_1 + 2b^{(1)})\big], \\
X_2^+ &= H_2 X_1^+ + D_2\big[(1-2r)X_2 + r(-Y_2 + 2a^{(2)})\big],
\end{aligned} \label{eq:dyn}
\end{equation}
written compactly as $v^+ = T(\kappa)v + f(\kappa)$ with $v = (X_1, Y_2, Y_1, X_2)$. At the fixed point, let $x_c = p_1\tr X_1$, $y_c = p_2\tr Y_2$, $\tilde{x}_c = x_c - x^\star$, $\tilde{y}_c = y_c - y^\star$, $e_1 = X_1 - x_c\one$, $e_2 = Y_2 - y_c\one$, $z_1 = Y_1 - y_c\one$, $z_2 = X_2 - x_c\one$, $\delta_y = p_1\tr z_1$, $\delta_x = p_2\tr z_2$, and stack $\delta = (\delta_y, \delta_x)\tr$. With $R_{t,0} \triangleq (I - D_t)^{-1}$, the effective observation weights are $w_2\tr \triangleq p_1\tr R_{1,0}H_1$ and $w_1\tr \triangleq p_2\tr R_{2,0}H_2$, with $w_t \ge 0$ and $\one\tr w_t = 1$. With additive zero-mean gradient noise and $\rho(T) < 1$, the steady-state mean equals the noise-free fixed point, and centroid MSE splits as $B + N_z$, with squared bias $B = \tilde{x}_c^2 + \tilde{y}_c^2$ (summed over coordinates) and noise variance $N_z$. Since $p_t\tr e_t = 0$, the $p_t$-weighted squared bias of the agents' own strategies splits exactly as
\begin{equation}
B_{\mathrm{node}} = B + \textstyle\sum_{t}\sum_{k} p_{t,k}\, e_{t,k}^2. \label{eq:node}
\end{equation}

\section{Main Results}

We assume throughout: \textbf{(S)} the quadratic game above with identical node Hessians; $A_t$ left-stochastic and primitive; $C$ left-stochastic and irreducible; $\rho(T(\kappa)) < 1$. Under these structural assumptions, $0 < \mu < 2/3$ and $0 \le r \le 1/2$ guarantee $\rho(T(\kappa)) < 1$ for every admissible topology (Appendix). Short proofs appear in the Appendix; full proofs and derivations are in the supplementary material. We call $C$ \emph{column-scaled} when $C^{(t)} = A_t\,\mathrm{diag}(\one - H_t\one)$, the construction in the code \cite{zhao2026code} of \cite{zhao2026mlsp}; it is assumed only where stated.

\begin{lemma}[Centroid decoupling]\label{lem:decouple}
At the noise-free fixed point, the centroid errors satisfy
\begin{equation}
2\tilde{x}_c + \tilde{y}_c = -\delta_y, \qquad -\tilde{x}_c + 2\tilde{y}_c = \delta_x, \label{eq:decouple}
\end{equation}
and hence $B = (\norm{\delta_y}^2 + \norm{\delta_x}^2)/5$.
\end{lemma}
\begin{proof}
Left-multiply the first two equations of \eqref{eq:dyn} at the fixed point by $p_1\tr$ and $p_2\tr$, use $p_t\tr A_t\tr = p_t\tr$, divide by $\mu$, and subtract \eqref{eq:ne}. This gives $L(\tilde{x}_c, \tilde{y}_c)\tr = (-\delta_y, \delta_x)\tr$ with $L = \bigl(\begin{smallmatrix} 2 & 1 \\ -1 & 2 \end{smallmatrix}\bigr)$, and $L\tr L = 5I$.
\end{proof}

\begin{theorem}[Two-scale reduction]\label{thm:main}
Let $R_t \triangleq (I - (1-2r)D_t)^{-1}$, $g_t \triangleq r p_t\tr R_t D_t\one$, $U_1 \triangleq 2\tilde{b}^{(1)} + e_1$, and $U_2 \triangleq 2\tilde{a}^{(2)} - e_2$. For $0 \le 2r \le 1$, $R_t \ge 0$ exists, $0 \le g_t \le 1/2$, and at the fixed point
\begin{equation}
\underbrace{\begin{pmatrix} 1 & g_1 \\ -g_2 & 1 \end{pmatrix}}_{G}
\begin{pmatrix} \delta_y \\ \delta_x \end{pmatrix}
= \begin{pmatrix} p_1\tr R_1\big[H_1 e_2 + r D_1 U_1\big] \\ p_2\tr R_2\big[H_2 e_1 + r D_2 U_2\big] \end{pmatrix}, \label{eq:thm1}
\end{equation}
with $\det G = 1 + g_1g_2 \in [1, 5/4]$.
\end{theorem}
\begin{proof}
Subtracting $y_c\one$ from the third equation of \eqref{eq:dyn} and using $H_1\one + D_1\one = \one$ gives $(I - (1-2r)D_1)z_1 = H_1e_2 + rD_1(X_1 - 2y_c\one + 2b^{(1)})$. By \eqref{eq:ne} and Lemma~\ref{lem:decouple}, $X_1 - 2y_c\one + 2b^{(1)} = (\tilde{x}_c - 2\tilde{y}_c)\one + U_1 = -\delta_x\one + U_1$; left-multiplying by $p_1\tr R_1$ gives the first row. The second row follows from $-Y_2 - 2x_c\one + 2a^{(2)} = \delta_y\one + U_2$. The Neumann series gives $R_t \ge 0$, and $R_tH_t\one + 2rR_tD_t\one = \one$ gives $g_t \le 1/2$.
\end{proof}

The off-diagonal entries of $G$ have opposite signs. Let $h = (h_1, h_2)\tr$ be the right-hand side of \eqref{eq:thm1}. Since $p_1\tr R_1H_1\one = 1 - 2g_1$, $h_1$ weighs Team~2's disagreement $e_2$ with total weight $1 - 2g_1$ instead of $1$ (exactly $(1 - 2g_1)e_{2,s}$ for a single source $s$): inference \emph{attenuates} what CD observes and \emph{adds} the term $rp_1\tr R_1D_1U_1$.

Let $\mathcal{M}_t \triangleq I - A_t\tr + \one p_t\tr$ (invertible), $\Phi_t \triangleq \mathcal{M}_t^{-1}A_t\tr$, and define the first-order own offsets $\hat{e}_1 \triangleq 2\mu\Phi_1\tilde{a}^{(1)}$ and $\hat{e}_2 \triangleq 2\mu\Phi_2\tilde{b}^{(2)}$.

\begin{lemma}[Own consensus offsets]\label{lem:own}
For any fixed $\kmax < \infty$, $\kappa \in [0, \kmax]$, and sufficiently small $\mu$, $e_t = \hat{e}_t + \OO(\mu^2)$. If each $D_t$ lies within $\OO(\varepsilon_t)$ of a fixed primitive row-stochastic matrix $\bar{D}_t$ with left Perron vector $\bar{p}_t$ ($\bar{p}_t\tr\bar{D}_t = \bar{p}_t\tr$, $\one\tr\bar{p}_t = 1$) (weak coupling, (W)), the remainder is uniform as $\varepsilon_1, \varepsilon_2 \downarrow 0$. Replacing $e_t$ by $\hat{e}_t$ in \eqref{eq:thm1} yields $\hat{\delta}$ satisfying, with $E \triangleq \max_t\norm{e_t - \hat{e}_t}_\infty$,
\begin{equation}
\norm{\delta - \hat{\delta}}_\infty \le \frac{1 - g_1g_2}{1 + g_1g_2}\,E \le E = \OO(\mu^2). \label{eq:closed_err}
\end{equation}
\end{lemma}

Since $\hat{e}_t$ is $\kappa$-independent, \eqref{eq:node} yields $B_{\mathrm{node}}(\kappa) - B_{\mathrm{node}}(0) = B(\kappa) - B(0) + \OO(\mu^3)$: intra-team averaging sets a $\kappa$-independent disagreement floor, and inference acts, at leading order, only on the centroid. Opponent estimates differ: with one source per direction they agree exactly under CD but not for $\kappa > 0$, consistent with the larger consensus error of ATC-ITC in \cite[Fig.~1(b)]{zhao2026mlsp}.

\begin{corollary}[Leading-order bias]\label{cor:affine}
For a fixed topology and $\kappa \in [0, \kmax]$, as $\mu \downarrow 0$, $\delta = \mu(\alpha_0 + \kappa\alpha_1) + \OO(\mu^2)$ uniformly in $\kappa$, where $\alpha_j = (\alpha_j^y, \alpha_j^x)\tr$ with
\begin{align*}
\alpha_0^y &= 2w_2\tr\Phi_2\tilde{b}^{(2)}, & \alpha_1^y &= 2p_1\tr R_{1,0}D_1\tilde{b}^{(1)}, \\
\alpha_0^x &= 2w_1\tr\Phi_1\tilde{a}^{(1)}, & \alpha_1^x &= 2p_2\tr R_{2,0}D_2\tilde{a}^{(2)}.
\end{align*}
With $a_0 = \norm{\alpha_0}^2$, $a_1 = \ip{\alpha_0}{\alpha_1}$, and $a_2 = \norm{\alpha_1}^2$ (summed over coordinates), $B/\mu^2 = (a_0 + 2a_1\kappa + a_2\kappa^2)/5 + \OO(\mu)$; if $a_2 > 0$, the exact minimizer of $B$ on $[0, \kmax]$ is $\min\{\kmax, \max\{0, -a_1/a_2\}\} + \OO(\mu)$. Under (W) with $\bar{p}_t = p_t$ (automatic for column-scaled $C$) and $\varepsilon_1 = \varepsilon_2$, uniformly in $\eta \triangleq 2\mu/\varepsilon_1$,
\begin{equation}
\frac{B}{\mu^2} = \frac{F(\kappa)}{5} + \OO(\mu), \qquad F(\kappa) = \frac{a_0 + 2a_1\kappa + a_2\kappa^2}{1 + 2\eta\kappa + \tfrac{5}{4}\eta^2\kappa^2}. \label{eq:symgap}
\end{equation}
$F$ is non-decreasing at $\kappa = 0$ iff $a_1 > \eta a_0$, or $a_1 = \eta a_0$ and $a_2 \ge \tfrac{5}{4}\eta^2 a_0$. This holds for every $\eta \ge 0$ iff $a_0 = 0$; then $F$ is strictly increasing on $\kappa \ge 0$ when $a_2 > 0$.
\end{corollary}

We call \eqref{eq:symgap} the \emph{attenuation model}: its numerator is the affine limit, and its denominator reflects $1 - 2g_t = (1 + \kappa\eta_t)^{-1} + \OO(\mu)$ and is $18.25$ at $\kappa = 1$, $\eta = 3$.

\begin{theorem}[Zero-offset conditions]\label{thm:zero}
For the offset $\delta_y$ (exchange the teams for $\delta_x$):

(i) \emph{Sources.} The following are equivalent: (a) $A_2w_2 = p_2$; (b) $\alpha_0^y = 0$ for all $\tilde{b}^{(2)} \perp p_2$; (c) at any $\mu$ at which CD is stable, $\delta_y(0) = 0$ for all targets meeting the mean constraints. With a single source node $s$, (a) reads $A_2\mathbf{e}_s = p_2$.

(ii) \emph{Receivers.} $\alpha_1^y = 0$ for all $\tilde{b}^{(1)} \perp p_1$ iff $C^{(1)}p_1 = \lambda_1p_1$. Then, for $2r \le 1$, $g_1 = r\lambda_1/(\varepsilon_1 + 2r\lambda_1)$ and $h_1 = w_2\tr e_2/(1 + \kappa\eta_1\lambda_1)$. If $C$ is column-scaled, $\alpha_1^y = -2\omega_1\tr\Phi_1\tilde{b}^{(1)}$ with receiving weights $\omega_1 \triangleq \mathrm{diag}(H_1\one)R_{1,0}\tr p_1$ ($\omega_1 \ge 0$, $\one\tr\omega_1 = 1$), and the condition reads $A_1\omega_1 = p_1$ ($A_1\mathbf{e}_j = p_1$ for a single receiving node $j$).

(iii) $B(\kappa) = 0$ for all admissible targets at every stable $(\mu, \kappa)$ with $2r \le 1$ iff (i) and (ii) hold for both offsets.
\end{theorem}

\textit{Interpretation:} At $\kappa = 0$, $\delta_y(0) = w_2\tr e_2 = (A_2w_2 - p_2)\tr u_2$, with $u_2$ Team~2's pre-combination strategy: the CD bias is the \emph{sampling error} of observing an internally disagreeing team through weights $w_2$ that $A_2$ does not map to $p_2$. For one column-scaled link from $s$ to $j$, $\delta_y/\mu = 2[\Phi_2\tilde{b}^{(2)}]_s - 2\kappa[\Phi_1\tilde{b}^{(1)}]_j + \OO(\mu)$. With Metropolis weights, $A_t\mathbf{e}_k = p_t$ iff agent $k$ neighbors all its teammates: any agent of a complete team, but only the hub of a star. On one side, (i) and (ii) together remove its forcing term $h_1$, but $\delta_y$ can persist through $G$; both conditions on both sides give $\delta = 0$. Under (i) alone, $h_1(0) = 0$ and inference only adds to it; under (ii) alone, it scales $h_1$ by $(1 + \kappa\eta_1\lambda_1)^{-1}$; otherwise the two terms have unrelated signs and can cancel.

\begin{example}[Exact bias cancellation at $\kappa = 1/2$]\label{ex:twonode}
Let $K_1 = K_2 = 2$, $M = 1$, $p = (\tfrac{1}{2}, \tfrac{1}{2})\tr$, $\nu = (1, -1)\tr$, $a^{(t)} = 0$, $b^{(t)} = \nu$, $\mu = \tfrac{1}{10}$, $\varepsilon = \tfrac{1}{5}$, $\lambda = \tfrac{4}{5}$, $A_1 = p\one\tr$, and $A_2 = \bigl(\begin{smallmatrix} 3/4 & 1/4 \\ 1/4 & 3/4 \end{smallmatrix}\bigr)$. For any fixed $\tau \in (-1, 1)$, set $\pi = (\tfrac{1+\tau}{2}, \tfrac{1-\tau}{2})\tr > 0$, $D_1 = \lambda\one\pi\tr$, $D_2 = \lambda\one p\tr$, $H_1 = \varepsilon\one(1,0)$, and $H_2 = \varepsilon\one p\tr$ (not column-scaled). Then $e_1 = 0$, $e_2 = s\nu$ with $s = 2\mu/(1+2\mu) = \tfrac{1}{6}$, $g_1 = g_2 = r\lambda/(\varepsilon + 2r\lambda)$, $h_1 = (\varepsilon s + 2r\lambda\tau)/(\varepsilon + 2r\lambda)$, and $h_2 = 0$, so Theorem~\ref{thm:main} yields
\begin{equation}
B(\kappa) = \frac{(\varepsilon s + 2\kappa\mu\lambda\tau)^2}{5\big[(\varepsilon + 2\kappa\mu\lambda)^2 + (\kappa\mu\lambda)^2\big]}. \label{eq:twonode}
\end{equation}
Taking $\tau = -\tfrac{5}{12}$ ($\pi = (\tfrac{7}{24}, \tfrac{17}{24})\tr$) makes the numerator of \eqref{eq:twonode} vanish at $\kappa = \tfrac{1}{2}$. With $\sigma = 0.01$, $\rho(T) = 0.895, 0.847, 0.806$ and centroid MSE $= 5.56\times10^{-3}, 2.82\times10^{-6}, 1.64\times10^{-3}$ at $\kappa = 0, \tfrac{1}{2}, 1$ (Table~III). Because $e_2 = s\nu$ for all $\kappa$, \eqref{eq:node} gives $B_{\mathrm{node}} = B + \tfrac{1}{36}$, so $\kappa = 1/2$ attains the disagreement floor.
\end{example}

\begin{remark}[The benchmark has no sampling error]\label{rem:bench}
In the code \cite{zhao2026code} of \cite{zhao2026mlsp}, $A_1$ is complete and Team~2's sole cross-team source is a Metropolis hub, so (i) holds for both offsets and $B(0) = 0$ at every stable $\mu$: CD attains the global minimum of the squared bias, and inference has nothing to attenuate. Team~2's receiver is not the hub, so (ii) fails for $\delta_x$. As $a_0 = 0$, the attenuation model is strictly increasing (Corollary~\ref{cor:affine}).
\end{remark}

\section{Numerical Results}

We use the benchmark of \cite{zhao2026mlsp} ($K_1 = K_2 = 6$, $M = 20$, $\mu = 0.005$, $\sigma = 0.01$; in its code \cite{zhao2026code}, one cross-team link of weight $0.02$ per direction with column scaling, so $\varepsilon_t \approx 0.0033$ and $\eta \approx 3$), denoted \topo{ORIG}, and a $2\times 2$ factorial where each $A_t$ is complete (\topo{C}) or a 6-node ring (\topo{R}): \topo{CC}, \topo{RC}, \topo{CR}, \topo{RR} (first letter for $A_1$). Steady-state quantities are computed from the exact fixed point and discrete Lyapunov equation; on \topo{RR} they match 50-run, $16{,}000$-iteration Monte Carlo averages within $0.08\%$ and the output of the code \cite{zhao2026code} for \cite[Fig.~1]{zhao2026mlsp} within $1.4\%$.

\textit{Bias versus noise:} On \topo{ORIG}, the centroid MSE grows $15.3\times$ from $\kappa = 0$ to $1$ while its noise-induced component falls ($N_z(1)/N_z(0) = 0.936$; $0.985$ and $0.921$ at $\mu = 10^{-4}, 10^{-3}$); as $B(0) = 0$, bias is $94\%$ of the MSE at $\kappa = 1$. Across all five configurations, $N_z(\kappa)/N_z(0)$ agrees within $10^{-3}$ (supplementary material).

\begin{table}[t]
\centering
\caption{First-order coefficients ($\mu \to 0$, per coordinate; column-scaled $C$). By Theorem~\ref{thm:zero}, the zeros of $\alpha_0$ ($\alpha_1$) mark the offsets meeting (i) ((ii)).}
\label{tab:alpha}
\begin{tabular}{@{}lcccc@{}}
\toprule
Configuration & $\alpha_0^y$ & $\alpha_1^y$ & $\alpha_0^x$ & $\alpha_1^x$ \\
\midrule
\topo{CC} (both complete) & $0$ & $0$ & $0$ & $0$ \\
\topo{RC} ($A_1$ ring) & $0$ & $2$ & $-5$ & $0$ \\
\topo{CR} ($A_2$ ring) & $2$ & $0$ & $0$ & $11$ \\
\topo{RR} (both rings) & $2$ & $2$ & $-5$ & $11$ \\
\topo{ORIG} \cite{zhao2026mlsp} & $0$ & $0$ & $0$ & $1.571$ \\
\bottomrule
\end{tabular}
\end{table}

\begin{table}[t]
\centering
\caption{Closed-form Theorem~\ref{thm:main} (with Lemma~\ref{lem:own}) vs.\ exact bias ($\sigma = 0$). Ratio: $B(0)/B(\kappa^\star)$. Err.: relative error of the last metric.}
\label{tab:val}
\footnotesize
\setlength{\tabcolsep}{2.8pt}
\begin{tabular}{@{}lccc@{}}
\toprule
Config.\ ($\mu$): Metric & Closed & Exact & Err. \\
\midrule
\topo{ORIG} ($5\!\times\!10^{-3}$): $B(1)$ & $1.2627\!\times\!10^{-5}$ & $1.2634\!\times\!10^{-5}$ & $0.05\%$ \\
\topo{RC} ($5\!\times\!10^{-3}$): $B(1)/B(0)$ & $0.0630$ & $0.0638$ & $1.2\%$ \\
\topo{CR} ($5\!\times\!10^{-3}$): $\kappa^\star$\,/\,ratio & $0.11$\,/\,$1.312$ & $0.10$\,/\,$1.305$ & $0.5\%$ \\
\topo{RR} ($5\!\times\!10^{-3}$): $\kappa^\star$\,/\,ratio & $0.51$\,/\,$22.21$ & $0.50$\,/\,$21.97$ & $1.1\%$ \\
\bottomrule
\end{tabular}
\end{table}

\begin{figure}[t]
\centering
\includegraphics[width=0.8\columnwidth]{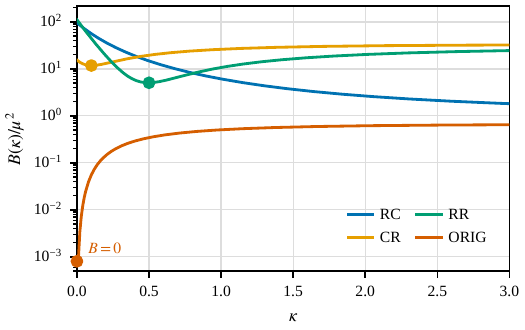}
\caption{Normalized centroid bias $B(\kappa)/\mu^2$ ($\sigma = 0$) for the $2\times 2$ intra-team topology factorial and \topo{ORIG} at $\mu = 0.005$. \topo{CC} has zero bias for all $\kappa$ and is omitted. \topo{ORIG} ($a_0 = 0$) is unbiased at $\kappa = 0$ (axis floor) and increases over $[0, 3]$. Filled circles mark minimizers over $[0, 3]$ for \topo{ORIG}, \topo{CR}, and \topo{RR}; \topo{RC} decreases at every stable grid point tested.}
\label{fig:mech}
\end{figure}

\textit{Mechanism (Table~\ref{tab:alpha}, Fig.~\ref{fig:mech}):} \topo{CC} meets Theorem~\ref{thm:zero}(iii) and has zero bias for all $\kappa$; \topo{ORIG} has $a_0 = 0$. In \topo{RC} and \topo{CR}, (i) and (ii) fail in different offsets, so $a_1 = 0$ and the affine limit predicts a bias growing with $\kappa$. At $\eta \approx 3$ attenuation prevails instead: on \topo{RC}, $B(1)/B(0) = 0.064$ ($F$: $0.064$; affine limit: $1.16$), and \topo{CR} has an interior minimizer $\kappa^\star = 0.10$ ($B(0)/B(\kappa^\star) = 1.31\times$). On \topo{RR}, opposing offsets ($a_1 < 0$) yield $\kappa^\star = 0.50$, reducing the centroid bias $22.0\times$ relative to CD.

\begin{figure}[t]
\centering
\includegraphics[width=0.8\columnwidth]{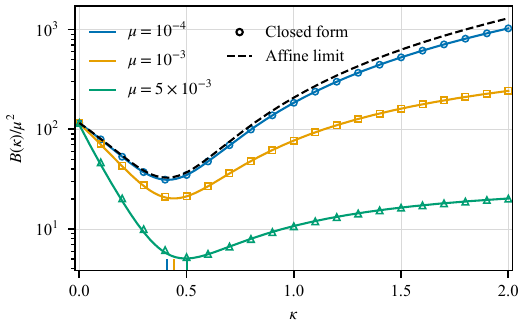}
\caption{Exact normalized bias $B(\kappa)/\mu^2$ (lines) and closed-form Theorem~\ref{thm:main} + Lemma~\ref{lem:own} (markers, every $0.1$) on \topo{RR} for $\mu \in \{10^{-4}, 10^{-3}, 5\times10^{-3}\}$ ($\sigma = 0$); dashed: affine limit (Corollary~\ref{cor:affine}); ticks: exact $\kappa^\star$.}
\label{fig:eta}
\end{figure}

\textit{Role of $\eta$ (Table~\ref{tab:val}, Fig.~\ref{fig:eta}):} On \topo{RR}, $\kappa^\star$ shifts from $0.41$ at $\mu = 10^{-4}$ (affine limit: $51/125 = 0.408$) to $0.44$ at $\mu = 10^{-3}$ and $0.50$ at $\mu = 0.005$. The affine limit is accurate only for $\eta \ll 1$, whereas Theorem~\ref{thm:main} with Lemma~\ref{lem:own} tracks the exact bias on \topo{RR} within $6.8\%$ across $\kappa \in [0, 2]$ at $\eta \approx 3$ ($0.07\%$ on \topo{ORIG}).

\begin{figure}[t]
\centering
\includegraphics[width=0.8\columnwidth]{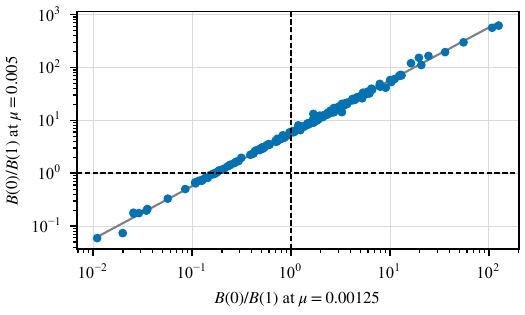}
\caption{Paired $B(0)/B(1)$ over $199$ random sparse instances at $\mu = 0.00125$ (horizontal, $\eta \approx 0.75$) and $\mu = 0.005$ (vertical, $\eta \approx 3$); $\sigma = 0$, $M = 1$. Beyond a dashed line, $\kappa = 1$ has a lower centroid bias than CD; solid line: factor $5.7$ predicted by \eqref{eq:symgap}. One tie meeting Theorem~\ref{thm:zero}(iii) is omitted.}
\label{fig:gen}
\end{figure}

\textit{Generality (Fig.~\ref{fig:gen}):} On $200$ random sparse instances (random geometric graphs, Metropolis $A_t$, one column-scaled link per direction; supplementary material) at $\mu = 0.005$ and $\sigma = 0$, $\kappa = 1$ lowers the centroid bias relative to CD on $177$ (median $12.1\times$), raises it on $22$, and ties on one that meets Theorem~\ref{thm:zero}(iii) ($B \equiv 0$). Over the other $199$, $B(0)/B(1)$ has median $10.1$ (quartiles $3.1$, $18.1$), $\rho(T(1)) \le \rho(T(0))$ throughout, and $B_{\mathrm{node}}$ improves by a median $1.13\times$ only. At $\mu = 0.00125$ ($\eta \approx 0.75$), $\kappa = 1$ wins on $127$ (median $1.75\times$). By \eqref{eq:symgap}, $B(0)/B(1) \approx a_0(1 + 2\eta + \tfrac{5}{4}\eta^2)/(a_0 + 2a_1 + a_2)$, so raising $\mu$ from $0.00125$ to $0.005$ multiplies it by $18.25/3.20 \approx 5.7$ whatever $a_0$, $a_1$, $a_2$; the observed factor has median $5.77$ (Fig.~\ref{fig:gen}), so $50$ instances switch from harmed to helped and none switch back. The attenuation model with the measured unequal gaps (supplementary eq.~(10)) predicts the sign of $B(1) - B(0)$ on all $199$ at both step sizes, and on $1196$ and $1197$ of $1200$ further instances. At $\mu = 0.00125$, $\kappa^\star > 1$ on $91$ instances, so $\kappa > 1$ is not detrimental per se.

\textit{Beyond identical quadratics:} Heterogeneous node curvatures add to Lemma~\ref{lem:decouple} own-diffusion terms that are $\kappa$-independent to first order and act as an effective $\alpha_0$ (supplementary material), so CD can remain biased even under (i). Accordingly, adding $q(\norm{x - \mathbf{a}_k}_4^4 - \norm{y - \mathbf{b}_k}_4^4)$ to $J_k^{(1)}$ (mirrored; 50 Monte Carlo runs) reverses the benchmark trend: the \topo{ORIG} MSE decreases at every tested $\kappa \in (0, 6]$, by $1.84\times$ at $\kappa = 6$ for $q = 0.1$.

\section{Conclusion}

For quadratic zero-sum games, the steady-state cost of inference in competing diffusion is a deterministic centroid bias, not gradient noise. Inference attenuates the sampling error with which each team is observed and adds an offset of its own; Theorem~\ref{thm:zero} states when each vanishes, and $\eta$ sets their balance. The benchmark of \cite{zhao2026mlsp} has no sampling error, so inference there can only increase the bias; on sparse teams at the same step size, $\kappa = 1$ lowers it in most instances without slowing convergence, and the attenuation model predicts when it does. Online tuning (as $\kappa^\star$ depends on unknown targets), non-quadratic losses, and time-varying graphs are left for future work.

\appendix

\textit{Topology-independent stability:} Let $\Delta v = (\Delta X_1,\allowbreak \Delta Y_2,\allowbreak \Delta Y_1,\allowbreak \Delta X_2)$ be the difference of two trajectories of \eqref{eq:dyn} with $\norm{\Delta v}_\infty \le 1$. Row-stochasticity of $A_t\tr$ gives $\norm{\Delta X_1^+}_\infty, \norm{\Delta Y_2^+}_\infty \le c \triangleq |1-2\mu| + \mu < 1$ ($0 < \mu < 2/3$). For $0 \le r \le 1/2$, $|\Delta Y_1^+| \le cH_1\one + (1-r)D_1\one \le \one$ (similarly $\Delta X_2^+$). If $r > 0$, $\norm{T(\kappa)}_\infty < 1$. If $r = 0$, irreducibility yields $m$ with $\norm{D_t^m}_\infty < 1$, so $|\Delta Y_1^{(m)}| \le c\one + (1-c)D_1^m\one < \one$, giving $\norm{T(0)^m}_\infty < 1$ and $\rho(T(\kappa)) < 1$.

\textit{Proof of Theorem~\ref{thm:zero}:} (i) Since $A_2p_2 = p_2$ and $\one\tr A_2 = \one\tr$, $A_2$ commutes with $\mathcal{M}_2\tr = I - A_2 + p_2\one\tr$. Thus $\alpha_0^y = 2[(\mathcal{M}_2\tr)^{-1}A_2w_2]\tr\tilde{b}^{(2)}$ vanishes for all $\tilde{b}^{(2)} \perp p_2$ iff $A_2w_2 = c\mathcal{M}_2\tr p_2 = cp_2$; left-multiplying by $\one\tr$ gives $c = 1$, proving (a)~$\Leftrightarrow$~(b). At any fixed point, $Y_2 = A_2\tr u_2$ with $u_2$ the bracket in the second line of \eqref{eq:dyn}, so $w_2\tr e_2 = (A_2w_2 - p_2)\tr u_2$; at $\kappa = 0$, $Y_1 = R_{1,0}H_1Y_2$ gives $\delta_y(0) = w_2\tr e_2$ and (a)~$\Rightarrow$~(c). Conversely, for any $u \in \mathbb{R}^{K_2}$, setting $Y_2 = A_2\tr u$, $Y_1 = R_{1,0}H_1Y_2$, $X_1 = X_2 = 0$, $a^{(1)} = Y_1/2$, $b^{(2)} = [u - (1-2\mu)Y_2]/(2\mu)$, and constant $a^{(2)}, b^{(1)}$ with matching $p_t$-means gives the unique fixed point of \eqref{eq:dyn} with $u_2 = u$; hence $\delta_y(0) = 0$ for all admissible targets forces $A_2w_2 = p_2$, proving (c)~$\Rightarrow$~(a).

(ii) Set $V = C^{(1)}$ and $p = p_1 > 0$. Then $\alpha_1^y = 2[V(I-V)^{-1}p]\tr\tilde{b}^{(1)} = 0$ for all $\tilde{b}^{(1)} \perp p$ iff $V(I-V)^{-1}p = cp$ ($c \ge 0$), i.e., $Vp = \lambda p$ with $\lambda = c/(1+c)$. Since $\mathrm{diag}(p)^{-1}V\mathrm{diag}(p) \ge 0$ has row sum $\lambda$, $\lambda = \rho(V) = \lambda_1$. Conversely, $Vp = \lambda_1 p$ gives $p_1\tr R_1 = p_1\tr/(\varepsilon_1 + 2r\lambda_1)$, hence $g_1$, $rp_1\tr R_1D_1U_1 = 0$, and $p_1\tr R_1H_1 = \varepsilon_1w_2\tr/(\varepsilon_1 + 2r\lambda_1)$, i.e., $h_1$. If $C$ is column-scaled, $q \triangleq R_{1,0}\tr p_1 \ge 0$ satisfies $q = p_1 + A_1(q - \omega_1)$, so $\one\tr\omega_1 = 1$ and $q\tr D_1 = (q - p_1)\tr$. With $y \triangleq \mathcal{M}_1^{-1}\tilde{b}^{(1)}$, for which $p_1\tr y = 0$, $(I - A_1\tr)y = \tilde{b}^{(1)}$, and $A_1\tr y = \Phi_1\tilde{b}^{(1)}$, we get $\alpha_1^y/2 = q\tr\tilde{b}^{(1)} = (p_1 - A_1\omega_1)\tr y = -\omega_1\tr\Phi_1\tilde{b}^{(1)}$; the argument of (i) with $(A_1, \omega_1)$ replacing $(A_2, w_2)$ gives $A_1\omega_1 = p_1$.

(iii) Under (i), $w_2\tr e_2 = 0$ at every $\kappa$; with (ii), $h_1 = 0$. Likewise $h_2 = 0$, and $\det G \ge 1$ gives $\delta = 0$, so $B = 0$ by Lemma~\ref{lem:decouple}. Conversely, $B(0) = 0$ forces (i) by (c); Corollary~\ref{cor:affine} then gives $\delta = \mu\kappa\alpha_1 + \OO(\mu^2)$, forcing $\alpha_1 = 0$, i.e., (ii).

\clearpage
\renewcommand{\theequation}{\arabic{equation}}
\setlength{\abovedisplayskip}{3.5pt plus 1pt minus 1pt}
\setlength{\belowdisplayskip}{3.5pt plus 1pt minus 1pt}
\setlength{\intextsep}{4.5pt plus 1pt minus 1pt}
\twocolumn[
\begin{center}
{\large\bfseries Supplementary Material\par}
\vspace{1pt}
{\footnotesize\itshape ``When Does Opponent Inference Hurt? Topology-Dependent Centroid Bias in Competing Diffusion Networks'' --- Ye~Wei and Chengcheng~Wang\par}
{\scriptsize Numbering continues from the main letter ((9), Lemma~3, Table~III); stability and the proof of Theorem~2 appear in the Appendix.\par}
\vspace{2.5pt}
\hrule
\vspace{2.5pt}
\end{center}
]

\section*{A. Uniform Resolvent Bounds and Proof of Lemma~2}

We use $\norm{\cdot}_\infty$ with fixed $K_t, A_t$, bounded targets, and $\kappa \in [0, \kmax]$. Under \textbf{(W)}, $\norm{D_t - \bar{D}_t}_\infty \le c_0\varepsilon_t$ for primitive row-stochastic $\bar{D}_t$ ($\bar{p}_t\tr\bar{D}_t = \bar{p}_t\tr$, $\one\tr\bar{p}_t = 1$; $\bar{p}_t = p_t$ not assumed) as $\varepsilon_t \downarrow 0$.

\begin{lemma}[Uniform resolvent bounds]\label{lem:s_res}
Let $Q = I - \one p\tr$ and $R = (I - (1-2r)D)^{-1}$. Under (W), for small $\varepsilon > 0$ and $0 \le r \le 1/2$, a uniform $c > 0$ satisfies
\begin{equation}
\norm{R}_\infty \le \frac{c}{\varepsilon + 2r}, \qquad \norm{QR}_\infty \le c, \qquad \norm{H}_\infty \le c\varepsilon. \label{eq:s_res}
\end{equation}
\end{lemma}
\begin{proof}
Since $1$ is a simple eigenvalue of primitive row-stochastic $\bar{D}$ with projection $\one\bar{p}\tr$, Neumann expansion on a small circle around $1$ gives the rank-$1$ spectral projection $P = \one\bar{p}\tr + \OO(\varepsilon)$ of $D$ for $\lambda = 1 - \varepsilon$ ($DP = PD = \lambda P$). Setting $N \triangleq D - \lambda P$ and $\ell \triangleq \varepsilon + 2r\lambda$ gives $R = \ell^{-1}P + S(r)$, where $S(r) \triangleq [I - (1-2r)N]^{-1}(I - P)$ is uniformly bounded on $r \in [0, 1/2]$ for small $\varepsilon$ because $\rho(\bar{D} - \one\bar{p}\tr) < 1$ (no diagonalizability needed). For $\varepsilon < 1/2$, $\ell \ge (\varepsilon + 2r)/2$ gives $\norm{R}_\infty \le c/(\varepsilon + 2r)$; $Q\one = 0$ gives $QP = \OO(\varepsilon)$, hence $\norm{QR}_\infty \le c$; and $H \ge 0$, $H\one = (\bar{D} - D)\one$ yield $\norm{H}_\infty \le c_0\varepsilon$.
\end{proof}

\noindent\textbf{Proof of Lemma~2:} $\mathcal{M}_t v = 0 \Rightarrow p_t\tr v = 0, A_t\tr v = v \Rightarrow v = 0$ (primitivity), so $\mathcal{M}_t^{-1}$ exists and $p_t\tr\hat{e}_t = 0$. Applying $Q_t$ to (2) gives $e_1 = \hat{e}_1 - \mu\Phi_1(2e_1 + Q_1 z_1)$ and $e_2 = \hat{e}_2 + \mu\Phi_2(Q_2 z_2 - 2e_2)$. Set $E_0 = \max_t\norm{e_t}_\infty$, $Z = \max_t\norm{Q_t z_t}_\infty$, $U = \max(\norm{\tilde{a}^{(t)}}_\infty, \norm{\tilde{b}^{(t)}}_\infty)$. Theorem~1 ($\norm{G^{-1}}_\infty \le 3/2$) gives $\norm{\delta}_\infty \le c(E_0 + U)$. Applying $Q_t$ to $z_1 = R_1[H_1 e_2 + rD_1(U_1 - \delta_x\one)]$ and $z_2 = R_2[H_2 e_1 + rD_2(U_2 + \delta_y\one)]$ with $\norm{Q_t R_t}_\infty \le c$ (Lemma~\ref{lem:s_res}, or fixed topology) yields $Z \le c[E_0 + r(2U + E_0 + \norm{\delta}_\infty)] \le c(E_0 + rU)$. Substituting into the $e_t$ equations gives $E_0 \le c\mu(U + E_0)$; for $c\mu \le 1/2$, $E_0, Z = \OO(\mu U)$, so reinserting yields $e_t = \hat{e}_t + \OO(\mu^2)$ uniformly as $\varepsilon_t \downarrow 0$. Since $|h_t - \hat{h}_t| \le (1 - g_t)E$ and $G^{-1}$ cancels the linear $g_t$ terms in both rows, (6) follows and gives $|B - \hat{B}| \le c\mu^2(\norm{\hat{\delta}}_2 + \mu^2)$. \hfill$\square$

\section*{B. Proof of Corollary~1 (Affine Limit and Minimizer)}

For fixed topology and $\kappa \in [0, \kmax]$, $R_t - R_{t,0} = -2rR_{t,0}D_tR_t$ gives $R_t = R_{t,0} + \OO(\mu)$, $g_t = \OO(\mu)$ uniformly; Lemma~2 and Theorem~1 ($G^{-1} = I + \OO(\mu)$) yield $\delta = \mu(\alpha_0 + \kappa\alpha_1) + \OO(\mu^2)$ and $B/\mu^2 = \Psi(\kappa) + \OO(\mu)$, $\Psi(\kappa) \triangleq (a_0 + 2a_1\kappa + a_2\kappa^2)/5$. Eliminating $\delta, z$ via Theorem~1 gives $e = \mu[\psi(\mu, \kappa) + J(\mu, \kappa)e]$; since $\mathcal{M}_t^{-1}, R_t, G^{-1}$ are analytic near $\{0\}\times[0, \kmax]$ and $I - \mu J = I$ at $\mu = 0$, $e, \delta$ are analytic and vanish at $\mu = 0$, so $\beta_\mu \triangleq B/\mu^2$ satisfies $\beta_\mu' = \Psi' + \OO(\mu)$, $\beta_\mu'' = \Psi'' + \OO(\mu)$ uniformly. If $a_2 > 0$ and $\mu$ is small, $\beta_\mu'' > 0$ gives a unique minimizer $\kappa_\mu$. With $\kappa_0 = \min\{\kmax, \max\{0, -a_1/a_2\}\}$ and $\Delta = \kappa_\mu - \kappa_0$, $\Psi'(\kappa_0)\Delta \ge 0$ and $\beta_\mu'(\kappa_\mu)\Delta \le 0$ give $\tfrac{2a_2}{5}\Delta^2 \le (\Psi'(\kappa_\mu) - \beta_\mu'(\kappa_\mu))\Delta \le \sup|\Psi' - \beta_\mu'|\cdot|\Delta|$, hence $|\Delta| = \OO(\mu)$. \hfill$\square$

\section*{C. Attenuation Model (Corollary~1, Eq.~(7))}

\begin{proposition}[Attenuation model with unequal gaps]\label{prop:s_sym}
Assume (W) with $\bar{p}_t = p_t$. Set $\eta_t = 2\mu/\varepsilon_t$, $d_t = (1 + \kappa\eta_t)^{-1}$, $\gamma_t = (1 - d_t)/2$, $G_\gamma = \bigl(\begin{smallmatrix} 1 & \gamma_1 \\ -\gamma_2 & 1 \end{smallmatrix}\bigr)$. For small $\mu, \varepsilon_1, \varepsilon_2 > 0$, uniformly on $\kappa \in [0, \kmax]$ (arbitrary $\mu/\varepsilon_t$),
\begin{equation}
\frac{\delta}{\mu} = G_\gamma^{-1}\mathrm{diag}(d_1, d_2)(\alpha_0 + \kappa\alpha_1) + \OO(\mu), \label{eq:s_vec}
\end{equation}
reducing to (7) ($B/\mu^2 = F(\kappa)/5 + \OO(\mu)$) when $\varepsilon_1 = \varepsilon_2 = \varepsilon$.
\end{proposition}
\begin{proof}
Set $d_* = \varepsilon/\ell$ in $R = \ell^{-1}P + S(r)$. Since $\bar{p} = p$, $p\tr(I - P) = \OO(\varepsilon)$, so $p\tr S(r), p\tr S'(r) = \OO(\varepsilon)$. Canceling $P/\ell = d_*(P/\varepsilon)$ gives $p\tr(R - d_* R_0) = p\tr[S(r) - S(0)] + (1 - d_*)p\tr S(0) = \OO(r)$ ($\varepsilon(1 - d_*) \le 2r$). For $p\tr u = 0$, $Pu = \OO(\varepsilon\norm{u})$ gives $\norm{RDu} \le c\norm{u}$, so $\alpha_1 = \OO(1)$ and the $\hat{e}_t$ term in $\hat{U}_t$ is $\OO(r\mu)$. Thus $\hat{h}_t = \mu d_{*,t}(\alpha_{0,t} + \kappa\alpha_{1,t}) + \OO(\mu^2)$, $2g_t = 1 - d_{*,t} + \OO(r\varepsilon_t)$, and $0 \le d_* - d \le 2r$. Lemma~2 gives \eqref{eq:s_vec}; for $\varepsilon_1 = \varepsilon_2$, $G_\gamma\tr G_\gamma = (1 + \gamma_1^2)I_2$ and $(1 + \gamma_1^2)(1 + \kappa\eta)^2 = 1 + 2\eta\kappa + \tfrac{5}{4}\eta^2\kappa^2 \triangleq D_F$ give (7). Since $F(\kappa) - F(0) = [2(a_1 - \eta a_0)\kappa + (a_2 - \tfrac{5}{4}\eta^2 a_0)\kappa^2]/D_F$, the local and global criteria follow ($F$ non-decreasing at $0$ for all $\eta \ge 0 \Leftrightarrow a_0 = 0$, with $F'(\kappa) = 2a_2\kappa(1+\eta\kappa)/D_F^2 > 0$ if $a_2 > 0$).
\end{proof}

\section*{D. Heterogeneous Curvatures, Node Decomposition, and 4D Noise System}

With diagonal node curvatures $\Lambda_t = \mathrm{diag}(\ell^{(t)}) > 0$ and $\bar{\ell}_t = p_t\tr\Lambda_t\one$, left-multiplying the fixed point by $p_t\tr$ and subtracting the average-game equilibrium ($p_t\tr e_t = 0$) generalizes Lemma~1 to
\begin{equation}
\begin{pmatrix} \bar{\ell}_1 & 1 \\ -1 & \bar{\ell}_2 \end{pmatrix}
\begin{pmatrix} \tilde{x}_c \\ \tilde{y}_c \end{pmatrix}
= \begin{pmatrix} -\delta_y - c_x \\ \delta_x - c_y \end{pmatrix}, \label{eq:s_het}
\end{equation}
where $c_x = p_1\tr(\Lambda_1 - \bar{\ell}_1I)e_1$ and $c_y = p_2\tr(\Lambda_2 - \bar{\ell}_2I)e_2$ are own-diffusion biases, $\kappa$-independent to first order. They vanish for identical curvatures but not under condition~(i) of Theorem~2; a nonzero $c_y$ acts as an effective $\alpha_0$, which $\delta_x(\kappa)$ can partially offset. Writing $X_1 - x^\star\one = \tilde{x}_c\one + e_1$, $Y_2 - y^\star\one = \tilde{y}_c\one + e_2$ gives (3), and Lemma~2 gives $B_{\mathrm{node}}(\kappa) - B_{\mathrm{node}}(0) = B(\kappa) - B(0) + \OO(\mu^3)$.

Under zero-mean i.i.d.-in-time gradient noise ($n_{x,k}, n_{y,k}$; $n'_{y,k'}, n'_{x,k'}$), $A_t = p_t\one\tr$ and $C^{(t)}p_t = \lambda_t p_t$ close (2) on $m = (x_c, y_c, p_1\tr Y_1, p_2\tr X_2)\tr$: with $\xi = (p_1\tr n_x, p_2\tr n'_y, p_1\tr n_y, p_2\tr n'_x)\tr$, $\Omega = \mathbb{E}[\xi\xi\tr]$, $\vartheta = 1 - 2\mu$, $\zeta = 1 - 2r$, $\check{m} = m - \mathbb{E}[m]$ obeys $\check{m}^+ = T_4\check{m} + L_4\xi$:
{\scriptsize
\begin{equation}
\setlength{\arraycolsep}{1.6pt}
T_4 = \begin{pmatrix}
\vartheta & 0 & -\mu & 0 \\
0 & \vartheta & 0 & \mu \\
\lambda_1 r & \varepsilon_1\vartheta & \lambda_1\zeta & \varepsilon_1\mu \\
\varepsilon_2\vartheta & -\lambda_2 r & -\varepsilon_2\mu & \lambda_2\zeta
\end{pmatrix}\!,\;
L_4 = \begin{pmatrix}
-\mu & 0 & 0 & 0 \\
0 & -\mu & 0 & 0 \\
0 & -\varepsilon_1\mu & \lambda_1 r & 0 \\
-\varepsilon_2\mu & 0 & 0 & \lambda_2 r
\end{pmatrix}\!. \label{eq:s_4d}
\end{equation}}
\noindent Since $P_m T = T_4 P_m$, $\rho(T_4) < 1$ and $\Sigma = T_4\Sigma T_4\tr + L_4\Omega L_4\tr$ yields $N_z = \Sigma_{11} + \Sigma_{22}$ per coordinate.

\clearpage
\twocolumn[
\begin{center}
{\large\bfseries Information for Reproducibility\par}
\vspace{1pt}
{\footnotesize\itshape ``When Does Opponent Inference Hurt? Topology-Dependent Centroid Bias in Competing Diffusion Networks'' --- Ye~Wei and Chengcheng~Wang\par}
\vspace{2.5pt}
\hrule
\vspace{2.5pt}
\end{center}
]

\section*{A. Code Availability and Computation Engine}

All figures and tables in the main letter are generated deterministically ($\sigma = 0$, no Monte Carlo) by Python/NumPy/SciPy code; the scripts and raw CSV outputs will be released at \href{https://github.com/weiye9123/competing-networks-centroid-bias}{\nolinkurl{github.com/weiye9123/competing-networks-centroid-bias}}. Quadratic steady-state quantities come from the exact noise-free fixed point $(I - T(\kappa))v = f(\kappa)$ and discrete Lyapunov equation $\Sigma = T\Sigma T\tr + L\Sigma_n L\tr$ (where $\Sigma_n = \sigma^2 I$: independent zero-mean noise of variance $\sigma^2$ on every component of all four gradient evaluations, own and inference, per agent and iteration).

\section*{B. Exact Experimental Specifications}

\noindent\textbf{1) Benchmark (\topo{ORIG}) and $2\times 2$ factorial (Tables~I--II, Figs.~1--2):} Teams have $K_1 = K_2 = 6$, $M = 20$, $\mu = 0.005$, $\sigma = 0.01$, and one directed cross-team link per direction (weight $0.02$; receiving node's column in $A_t$ scaled by $0.98$). Figs.~1--2 use $0.01$ grids over $[0, 3]$ and $[0, 2]$. On an extended $0.01$ grid over $[0, 6]$ ($\varepsilon_1 = 0.003333$, $\varepsilon_2 = 0.003319$), exact \topo{ORIG} bias rises on $[0, 4.04]$ (peak $B = 1.6335\times 10^{-5}$) and dips $-1.8\%$ to $1.6037\times 10^{-5}$ at $\kappa = 6$, while \topo{ORIG} noise variance is non-monotone ($N_z(1)/N_z(0) = 0.9358$, $N_z(6)/N_z(0) = 0.9470$). For \topo{RC}, scanning $[0, 210]$ (step $0.01$) verifies $\rho(T(\kappa)) < 1$ through $\kappa = 200.58$ ($\rho = 0.999976$ vs.\ $1.000076$ at $200.59$) with every increment $B(\kappa + 0.01) - B(\kappa) < 0$ (largest $-1.08\times 10^{-10}$) (the Appendix certifies $\kappa \le 100$).

\noindent\textbf{2) Random sparse instances (Fig.~3, Section~IV):} Seeds $0$--$199$ (generator of item~3) at $\mu = 0.005$ and $0.00125$, $\sigma = 0$; complete-graph controls ($A_t = \one\one\tr/6$, same draws) use seeds $1000$--$1199$ and have $B < 2\times 10^{-30}$. Scripts \texttt{experiments/sparse200.py} and \texttt{sparse200\_paired.py}. Seed~105 meets Theorem~2(i) and (ii) in both offsets ($B \approx 10^{-28}$ at every $\kappa$) and is counted as a tie; statistics use the other $199$. The $12$ ($11$) instances whose Team-2 (Team-1) source satisfies $A_tw_t = p_t$ have $|\delta_y(0)|$ ($|\delta_x(0)|$) $< 1.1\times 10^{-15}$. Sign of $B(1) - B(0)$ at $\mu = 0.005$, $0.00125$ on seeds $0$--$199$ ($200$--$1399$): attenuation model (10) with measured gaps $199$, $199$ of $199$ ($1196$, $1197$ of $1200$); Theorem~1 + Lemma~2 $194$, $198$ ($1196$, $1197$); equal-gap criterion $198$, $199$. Here $\varepsilon_1/\varepsilon_2 \in [0.930, 1.082]$. An independent implementation with a different random stream (\texttt{crosscheck/sparse\_kappa.py}) gives $89.0$--$96.0\%$ wins and medians $9.0$--$10.4\times$ over six blocks of $200$ at $\mu = 0.005$.

\noindent\textbf{3) Instance generator and the $\mu = 0.00125$ scan:} Each instance uses \texttt{numpy.random.default\_rng(seed)} (draw order in the script). Each team ($K_t = 6$) is a 2D random geometric graph on $[0, 1)^2$ (radius $0.45$; disconnected or complete graphs redrawn) with Metropolis weights $a_{k\ell} = 1/\max(d_k+1, d_\ell+1)$, so $p_t = \one/6$. One cross-team link per direction has uniformly drawn endpoints and weight $0.02$, with the receiving node's column of $A_t$ scaled by $0.98$; targets are centered i.i.d.\ $\mathcal{N}(0, 2^2)$, shared node by node ($a^{(1)} = a^{(2)}$, $b^{(1)} = b^{(2)}$), $M = 1$. At $\mu = 0.00125$ ($0.01$ grid over $[0, 5.99]$, all stable as $r \le 0.0075$; $199$ non-ties): $\kappa = 1$ wins/loses on $127$/$72$ (median $B(0)/B(1) = 1.75$, quartiles $0.53$, $3.20$); the best $\kappa \in [0, 1]$ gives a median $1.90\times$ over CD; $\kappa^\star > 1$ on $91$, $54$ at the scan edge; $B(0)/B(\kappa^\star)$ has median $2.48$ and $\min\{B(0), B(1)\}/B(\kappa^\star)$ median $1.32$; $\rho(T(\kappa))$ is non-increasing on $[0, \kappa^\star]$ throughout. Offline $\hat{\kappa}$ (Theorem~1 + Lemma~2): within $1\%$ of $B(\kappa^\star)$ on $195$ (95th pct.\ $0.61\%$; seeds 32, 64, 71, 101 exceed it, the largest two having $B(\kappa^\star) \le 1.3\times 10^{-4}B(0)$). Raising $\mu$ to $0.005$ multiplies $B(0)/B(1)$ by a median $5.77$ (quartiles $5.63$, $5.95$; range $3.71$--$7.90$), against $18.25/3.20 \approx 5.70$ from (7).

\noindent\textbf{4) Quartic perturbation and Monte Carlo checks:} For \topo{RR} and \topo{ORIG} with $q \in \{0, 0.1, 1\}$ ($\mu = 0.005, \sigma = 0.01, M = 20$), each $\kappa$ runs 50 seeds ($42$--$91$, shared across $\kappa$) for 8000 iterations, averaging the last 2000. The grid $\{0, 0.25, 0.5, 0.75, 1, 1.5, 2\}$ is refined to $[0.30, 0.70]$ (step $0.05$) on \topo{RR} and extended by $\{3, 4, 6\}$ on \topo{ORIG}. On \topo{ORIG} at $q = 0$, $\mathrm{MSE}(1)/\mathrm{MSE}(0) = 15.32$ (exact) / $15.36$ (MC). At $q = 0.1, 1$, MC MSE decreases at every tested $\kappa$; at $\kappa = 6$, $\mathrm{MSE}(0)/\mathrm{MSE}(6) = 1.842$ (paired $95\%$ CI $[1.8418, 1.8425]$) and $1.0227$ (CI excludes $1$). Exact-engine MC cross-checks: (i) \topo{ORIG}, 500 runs (seeds $42$--$541$), 4000 iters, 100-iter blocks for CD, ATC-ITC, and stage-switched schedules: at most $1/40$ blocks exceeded $\max(2\%, 3\,\mathrm{SEM})$ ($0$ for ATC-ITC); (ii) \topo{RR} ($q = 0$), 50 runs, 16{,}000 iters (last 4000 averaged) at $\kappa \in \{0.75, 1, 1.5\}$: signed relative diffs $+0.077\%, +0.059\%, +0.042\%$ (all inside $95\%$ CI).

\noindent\textbf{5) Example~1 and node-level values:} In Example~1 ($\tau = -5/12, \sigma = 0.01$), differentiating the 8D discrete Lyapunov equation at $\kappa = 1/2$ gives $B'(1/2) = 0$, $B''(1/2) = 1/45$, and $N_z'(1/2) \approx -1.4780\times 10^{-7}$, so noisy centroid MSE minimizes slightly above $1/2$ at $\kappa \approx 0.50000665$; $B_{\mathrm{node}} = B + 1/36 = 1/30, 1/36, 1/34$ at $\kappa = 0, 1/2, 1$. For \topo{RR} ($\mu = 0.005, \sigma = 0.01$), node-level MSE at $\kappa = 0.5$ is $0.9219\times$ CD ($1.085\times$ reduction vs.\ $21.8\times$ centroid MSE).

\noindent\textbf{6) Exact checks of the reductions:} Theorem~1 and the node identity (3) hold to $10^{-15}$ and $5.6\times 10^{-17}$; team-swap symmetry and Eq.~\eqref{eq:s_het} to $4\times 10^{-16}$ and $8.3\times 10^{-10}$; the 4D $N_z$ model is exact on \topo{CC} ($10^{-12}$) and within $4\times 10^{-4}$ elsewhere; on \topo{RR} at $\mu = 1.25\times 10^{-3}$, the closed form and the exact bias both give $\kappa^\star = 0.45$.

\section*{C. Verification Tables}

\begin{table}[h!]
\centering
\caption{Exact $8$-Dimensional Verification for Example~1 ($\tau = -5/12$, $\sigma = 0.01$).}
\label{tab:s_twonode}
\footnotesize
\setlength{\tabcolsep}{3.0pt}
\begin{tabular}{@{}ccccc@{}}
\toprule
$\kappa$ & $\rho(T(\kappa))$ & Squared Bias $B$ & Noise $N_z$ & Centroid MSE \\
\midrule
$0$ & $0.89474$ & $5.556\!\times\!10^{-3}$ & $2.973\!\times\!10^{-6}$ & $5.559\!\times\!10^{-3}$ \\
$0.5$ & $0.84681$ & $0$ ($2.2\!\times\!10^{-34}$) & $2.815\!\times\!10^{-6}$ & $2.815\!\times\!10^{-6}$ \\
$1$ & $0.80623$ & $1.634\!\times\!10^{-3}$ & $2.776\!\times\!10^{-6}$ & $1.637\!\times\!10^{-3}$ \\
\bottomrule
\end{tabular}
\end{table}


\begin{thebibliography}{18}

\bibitem{zhao2026mlsp}
Y. Zhao, H. Cai, and A. H. Sayed, ``On the convergence speed-accuracy trade-off in competing network learning,'' in \emph{Proc. IEEE Int. Workshop Mach. Learn. Signal Process. (MLSP)}, Atlanta, GA, USA, Sep. 2026.

\bibitem{zhao2026tsp}
Y. Zhao, H. Cai, and A. H. Sayed, ``Diffusion stochastic learning over adaptive competing networks,'' \emph{IEEE Trans. Signal Process.}, vol.~74, pp.~1141--1155, 2026.

\bibitem{vlaski2021}
S. Vlaski and A. H. Sayed, ``Competing adaptive networks,'' in \emph{Proc. IEEE Stat. Signal Process. Workshop (SSP)}, 2021, pp.~71--75.

\bibitem{shashkov2025}
V. Shashkov, F. R. M. Pavan, H. Cai, and A. H. Sayed, ``Stability and performance analysis of diffusion learning for two-network competing problems,'' in \emph{Proc. IEEE Int. Workshop Mach. Learn. Signal Process. (MLSP)}, 2025.

\bibitem{perng2026}
W. Perng, V. Shashkov, H. Cai, and A. H. Sayed, ``Diffusion stochastic learning over multi-team network games,'' in \emph{Proc. IEEE Int. Conf. Acoust., Speech Signal Process. (ICASSP)}, 2026.

\bibitem{yu2017}
C.-K. Yu, M. van der Schaar, and A. H. Sayed, ``Distributed learning for stochastic generalized Nash equilibrium problems,'' \emph{IEEE Trans. Signal Process.}, vol. 65, no. 15, pp. 3893--3908, Aug. 2017.

\bibitem{chen2012}
J. Chen and A. H. Sayed, ``Diffusion adaptation strategies for distributed optimization and learning over networks,'' \emph{IEEE Trans. Signal Process.}, vol. 60, no. 8, pp. 4289--4305, Aug. 2012.

\bibitem{sayed2014}
A. H. Sayed, ``Adaptation, learning, and optimization over networks,'' \emph{Found. Trends Mach. Learn.}, vol. 7, no. 4--5, pp. 311--801, 2014.

\bibitem{chen2015}
J. Chen and A. H. Sayed, ``On the learning behavior of adaptive networks---Part II: Performance analysis,'' \emph{IEEE Trans. Inf. Theory}, vol. 61, no. 6, pp. 3518--3548, Jun. 2015.

\bibitem{lou2016}
Y. Lou, Y. Hong, L. Xie, G. Shi, and K. H. Johansson, ``Nash equilibrium computation in subnetwork zero-sum games with switching communications,'' \emph{IEEE Trans. Autom. Control}, vol. 61, no. 10, pp. 2920--2935, Oct. 2016.

\bibitem{ye2018}
M. Ye, G. Hu, and F. L. Lewis, ``Nash equilibrium seeking for $N$-coalition noncooperative games,'' \emph{Automatica}, vol. 95, pp. 266--272, 2018.

\bibitem{pavel2020}
L. Pavel, ``Distributed GNE seeking under partial-decision information over networks via a doubly-augmented operator splitting approach,'' \emph{IEEE Trans. Autom. Control}, vol. 65, no. 4, pp. 1584--1597, Apr. 2020.

\bibitem{ye2023}
M. Ye, Q.-L. Han, L. Ding, and S. Xu, ``Distributed Nash equilibrium seeking in games with partial decision information: A survey,'' \emph{Proc. IEEE}, vol. 111, no. 2, pp. 140--157, Feb. 2023.

\bibitem{meng2023}
M. Meng and X. Li, ``On the linear convergence of distributed Nash equilibrium seeking for multi-cluster games under partial-decision information,'' \emph{Automatica}, vol. 151, Art. no. 110919, 2023.

\bibitem{deng2024}
Z. Deng and T. Chen, ``Distributed Nash equilibrium seeking for constrained multicluster games of second-order nonlinear multiagent systems,'' \emph{IEEE Trans. Autom. Control}, vol. 69, no. 11, pp. 7855--7862, Nov. 2024.

\bibitem{yuan2019}
K. Yuan, B. Ying, X. Zhao, and A. H. Sayed, ``Exact diffusion for distributed optimization and learning---Part I: Algorithm development,'' \emph{IEEE Trans. Signal Process.}, vol. 67, no. 3, pp. 708--723, Feb. 2019.

\bibitem{qu2018}
G. Qu and N. Li, ``Harnessing smoothness to accelerate distributed optimization,'' \emph{IEEE Trans. Control Netw. Syst.}, vol. 5, no. 3, pp. 1245--1260, Sep. 2018.

\bibitem{zhao2026code}
Code accompanying \cite{zhao2026mlsp}. [Online]. Available: \url{https://github.com/yikezhao0812/Competing-Networks}, commit \texttt{aa714a1}.

\end{thebibliography}
\end{document}